\documentclass{article}
\usepackage[
sortcites,
backend=biber,
style=numeric,
giveninits=true,
url=false,
isbn=false,
safeinputenc,
]{biblatex}
\usepackage{hyperref}

\usepackage{emsnewsletter}

\author{Isabel Beckenbach, Olaf Teschke}
\title{Submission patterns of mathematics at the arXiv in the age of AI\footnote{This column describes developments related to the use of AI in mathematics as of November 30th, 2026. Events until March 2027, the likely time of the publication, could therefore not be covered. Due to the rapidly changing environment, the reader is welcome to check which observations could be updated when incorporating more recent information. More recent metadata for such an analysis will continue to be available by the zbMATH Open APIs \cite{ST2021,FM2023}.}}

\begin{document}
   
\maketitle

\begin{abstract}
We analyze metadata and full-texts of arXiv submissions, combined with additional zbMATH Open author data, to examine how the use of AI tools has changed mathematical submissions in 2026.
\end{abstract}

\section{Introduction}

2026 marked the effective use of Large Language Models (LLMs) in mathematics research on a large scale. This development has been driven by many factors. Perhaps most importantly, the affinity of the mathematics community for open research principles enabled the digital accessibility of large parts of the assembled mathematical knowledge, e.g., through different sources like the arXiv or OA publications for full-texts, libraries of formalized mathematics like Mathlib, open computer algebra systems, community platforms like MathOverflow, or services like zbMATH Open for filtering results and definition of the corpus and trustworthy sources. Since this made mathematics statements often automatically verifiable in a comparatively cheap way, reasoning models became much more powerful through Reinforcement Learning with Verifiable Rewards (RLVR).   

Also, apart from widely publicized ``big results'' such as numerous counterexamples to long-standing hypotheses and (often already formalized) proofs of famous conjectures, the mathematical community has benefited from the enhanced access to routine techniques and knowledge hidden in the existing corpus, as well as quick feedback and hypotheses checking, enabling productive interaction by both interface and agentic access to LLMs. At the same time, natural questions arose about the compatibility of the use of advanced commercial tools with the principles of Open Science and FAIR data, which has been the very prerequisite of their mathematical power. The discussion of questions that address such diverse issues as accessibility and equity of tools, authorship responsibility, or proper provenance referencing, has evolved into many initiatives and recommendations\footnote{Perhaps most prominently, the Leiden Declaration on Artificial Intelligence and Mathematics \url{https://leidendeclaration.ai/}.}. 

This note is not intended to delve further into these issues, but just to analyze how the mathematical practice has changed over the last months from the viewpoint of arXiv submissions. The arXiv is a natural source to consider since, although other channels have evolved, it remains the main platform for mathematicians to share their results at scale. Its procedures require appropriate responsibility policies, and the established moderation process has proved to be capable of handling even significantly increased submission numbers so far\footnote{Although it required a significant strengthening of its policies, like a submission limit \url{https://blog.arxiv.org/2026/10/01/updated-rate-limit-policy/} -- which, however, does not affect much the math categories, as indicated below.}. Almost three years ago, a subset had been included into the zbMATH Open indexing framework to enable tracking the recent developments independent of publication delay \cite{BHT2024}. Especially, the combined data allow for addressing the question who is driving the growth of accepted preprints, and to compare it with earlier work (if existing).

\section{Growth of arXiv submissions and relation to AI}

The arXiv has recently experienced a significant increase in overall submissions \url{https://arxiv.org/stats/monthly_submissions}. While the figures for submissions for categories are not as up to date\footnote{\url{https://info.arxiv.org/about/reports/submission_category_by_year.html} shows the figures currently until Sep 1st, which misses -- as we may see below -- important recent numbers.}, they indicate that the growth in mathematics is disproportionally higher.  For our analysis we will concentrate on the selection of combinations of primary and secondary categories defined in \cite{BHT2024} with the aim of a most likely match to the zbMATH Open scope\footnote{The selection code, which has been slightly updated with respect to secondary categories as of Oct 1st, 2026, is published along with the dataset of this note at \url{https://zenodo.org/records/24946923}.}.
\begin{figure}[ht]
    \centering
    \includegraphics[width=\linewidth]{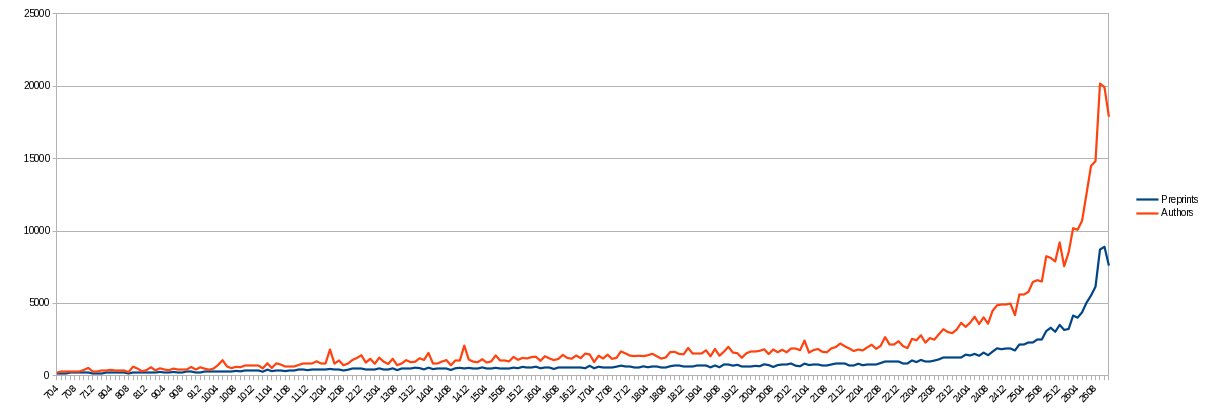}
    \caption{arXiv preprints/month covered in the zbMATH Open selection, and number of related identified authors}
\end{figure}

This diagram shows that the trajectory of a steady, rather moderate growth during the last ten years has been left only very recently, culminating in a duplication of the number of submissions just between May--Sep 2026. The policies implemented as of Oct 1st seem to be effective as a damper, although it remains unclear at this stage whether this will be sustainable. Since the growth of the number of identified authors even much surpasses the figure of preprints -- following the long-term trend to larger collaborations also visible in publication figures \cite{HT2023} -- there is obviously some leeway with respect to the monthly limit by choosing various authors as submitters. 

\begin{figure}[ht]
    \centering
    \includegraphics[width=0.9\linewidth]{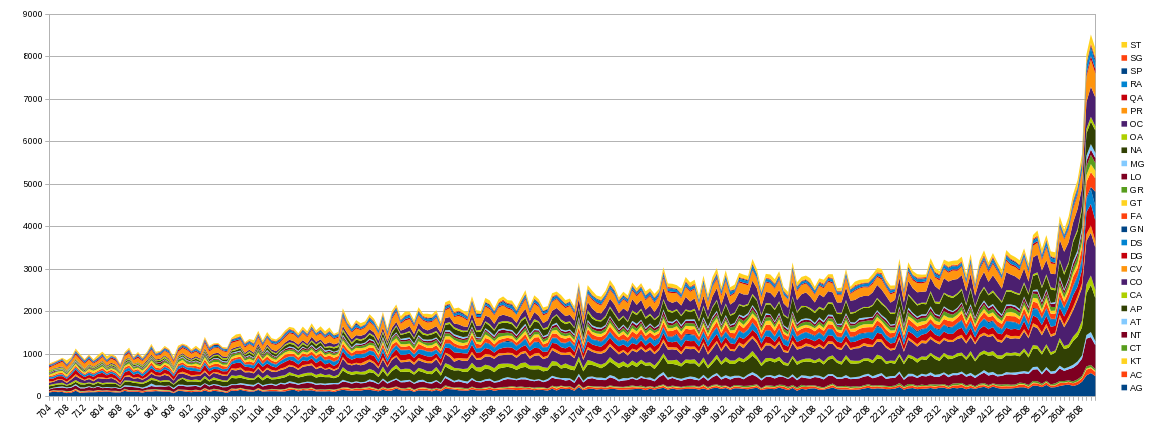}
    \caption{arXiv preprints/month in zbMATH Open selection with categories}
\end{figure}

This development affects basically all mathematics categories, although with some small variances (e.g., the growth in combinatorics and metric geometry is yet about 50\% steeper compared to category theory or \(K\)-theory, but significant anyway). In this column, we will therefore refrain from including more granular subject-specific figures in the further analysis.

It is a plausible guess that the recent acceleration is mostly AI-driven, but can this be substantiated? AI use has a large variety of facets, such as  fully (auto-)formalized proofs, code and computation support, to just improve writing and editing. To address this, AI declaration policies have been put forward, although it remains open what might be the best way to enforce them.

In fact, an analysis of full texts\footnote{The rest of this section relies on arXiv full-texts until Oct 2026 available at Hugging Face \url{https://huggingface.co/datasets/scholarweave/arxiv-latex}.} shows that AI-related content appeared on a larger scale in the math arXiv only since May 2026. 

The analysis is based on regular expressions applied to the LaTeX sources. The documents are divided into sections utilizing the underlying LaTeX structure. AI disclosures are detected by sentence-level rules that also take the sections into account; of particular interest are disclosure statements and acknowledgments. Lean usage is detected based on signals such as Mathlib imports, Lean code environments, blueprint macros, links to Lean repositories and phrases like ``formalized in Lean''. This leaves room for inaccuracies. However, a manual verification of 100 random ``declared\_use'' examples confirmed 98 of them to be correct. The data from Mar--Aug 2026 also match the results of \cite{JKS2026} where this timeframe had been analyzed in detail. The methods are described in more detail in the accompanying research data.

\begin{figure}[ht]
    \centering
    \includegraphics[width=\linewidth]{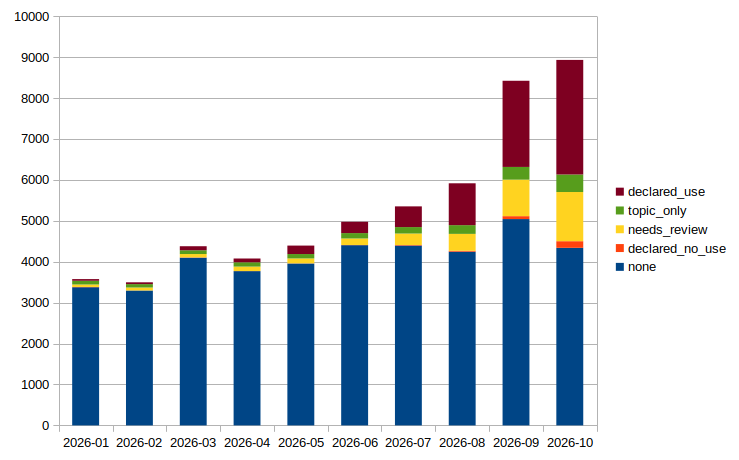}
    \caption{Facets of AI use in arXiv preprints in zbMATH Open}
\end{figure}

The methods allowed us to sort the submissions into the following categories: Preprints without detectable AI support, those with explicit AI declarations, those with explicit \text{non}-AI declaration, those with detectable AI-related topics (but no detectable use), and those without explicit declaration but indications of AI usage which could not be decided automatically. The first obvious takeaway is that indeed the number of full-texts without detectable AI support (plus the small number of explicit non-AI declaration) did, in fact, not increase, so we can legitimately attribute that growing corpus since May 2026 to AI usage (which will be referred to as ``AI bulge'' in the following) . 

The second positive observation is that, in fact, a majority of the additional submissions already contains an explicit AI declaration, so we can hope that the related policies will be broadly accepted and established in the community. At this stage, perhaps the largest gap in this regard is that most submissions without detectable AI support lack an explicit `non-AI' declaration. Another open issue is to improve and standardize the granularity of the statements.

An important subset in this regard are the papers which contain formalized mathematics, mostly in the form of Lean formalizations and verified proofs. Although formalized mathematics existed for a long time independently of recent LLM tools, its inclusion in papers gained traction only recently, basically in lockstep with the broad use of AI tools. Hence, it seems plausible that this is connected to the now powerful option of autoformalization.

\begin{figure}[ht]
    \centering
    \includegraphics[width=\linewidth]{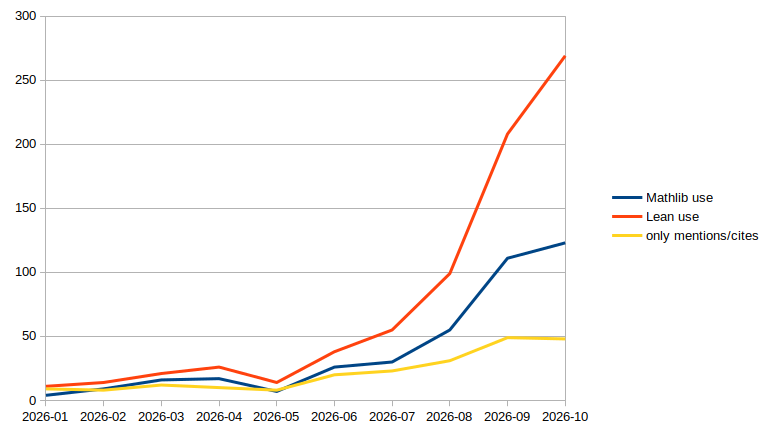}
    \caption{Lean and Mathlib usage and references in arXiv preprints in zbMATH Open}
\end{figure}

The diagram shows the share of explicit Lean (and, as a subset, Mathlib) usage in the zbMATH selection of the arXiv\footnote{Applying our methods to the full arXiv corpus leads to similar numbers in comparison with \url{https://paperswithlean.com}, so we expect that the figures provide meaningful information for this subset.}. The number of submissions with Lean from the second half of 2026 exceeds by far the total number of all earlier preprints of this kind, and its share has now stabilized at about 10\% of the number of submissions with explicit AI usage. Hence, one can expect that this becomes an established approach, simplifying the aspect of the verification of results (with the usual caveats that, e.g., the coincidence of formalized statements with the semantic of natural-language statements remain to be checked).

\section{Who drives the growth?}

Recent results enabled by increasingly powerful AI tools such as explicit counterexamples to long-standing conjectures, might have created the perception that access to powerful LLMs might be more important than mathematical experience to extend the mathematical knowledge. In addition, feedback from editors indicates that journals are currently overwhelmed with submissions which are often considered as ``AI slop''. This would suggest that many new authors would be connected with the growing submissions.

\begin{figure}[ht]
    \centering
    \includegraphics[width=\linewidth]{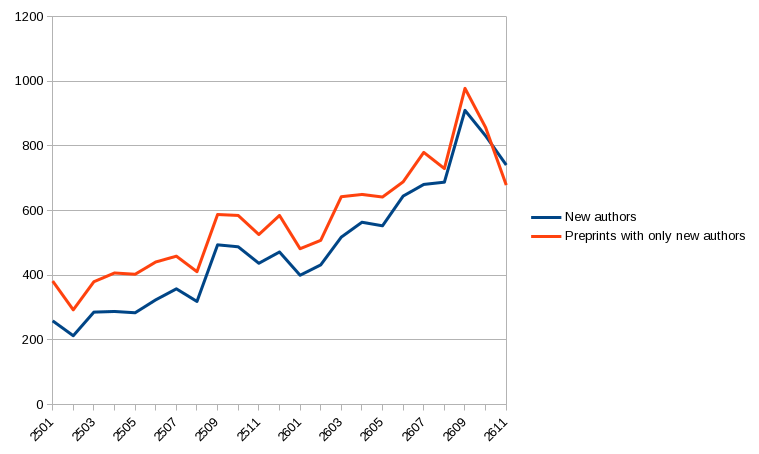}
    \caption{New authors at the arXiv per month, and papers \textit{only} connected with new authors}
\end{figure}

Indeed, the total number of new authors at the arXiv (i.e., those who have neither submitted to the arXiv before nor published in journals indexed in zbMATH Open), which had been rather stable for many years, increased significantly. However, the figures show that they still amount to just about 5\% of all authors present in the AI bulge, and this share has actually slightly decreased in the course of 2026. Clearly, this small share cannot explain the massive growth in submissions.

Even more telling is the number of preprints written \textit{only} by new authors: Their share has actually \textit{decreased} substantially, from about 17\% for most of 2025 to less than 10\% in Oct/Nov 2026. So in the AI bulge, new authors appear to be mostly involved in submissions together with established mathematicians, possibly also performing new roles in AI-supported papers which accompany traditional research procedures.

Since new authors are not responsible for the growth, one may ask about the career status of the mathematicians predominantly present in the AI bulge. As a proxy, we use the year of their first publication indexed in zbMATH Open, providing the following diagram:

\begin{figure}[ht]
    \centering
    \includegraphics[width=\linewidth]{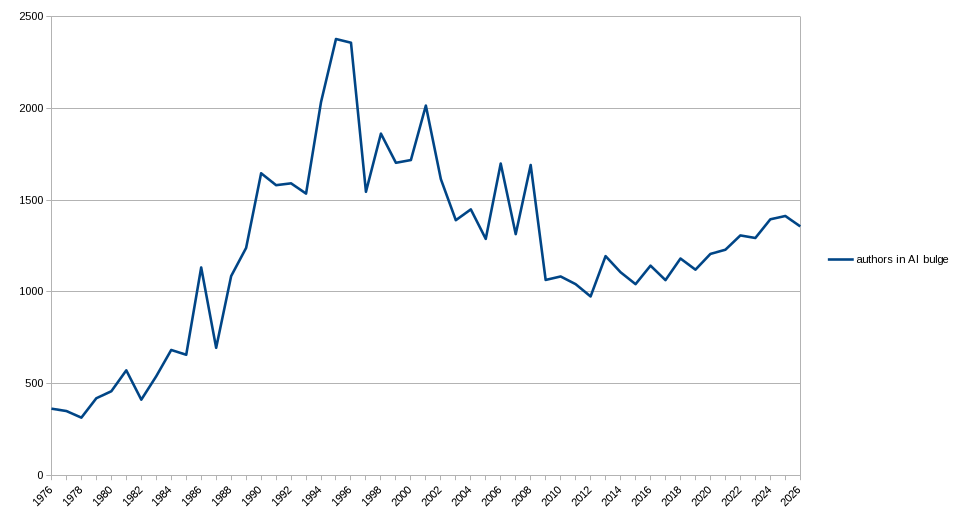}
    \caption{Distribution of authors in the AI bulge with respect to first publication year}
\end{figure}

We can observe a significant dominance of authors who started their publication career in the mid-90s. This might be partially explained by the fact that at this time the arXiv itself became de facto standard for several math communities, and for mathematicians who started their career at this time it might feel natural to share also their AI-supported results at this platform. However, the main other takeaway might be that, in fact, all generations of mathematicians are present in the AI bulge. In terms of percentage of actively publishing mathematicians, the figures for the younger generation are actually almost as high (about 45\%) as for the mid-90s generation. 

The other question is how the use of AI tools may impact the authors' productivity. Naturally, we can address this question only from a quantitative viewpoint, without claiming a meaningful evaluation of the quality of the results at this scale. The following diagram displays the quotient of the number of submissions in the AI bulge per generational cohort, gauged by their earlier publication frequency.

\begin{figure}[ht]
    \centering
\includegraphics[width=\linewidth]{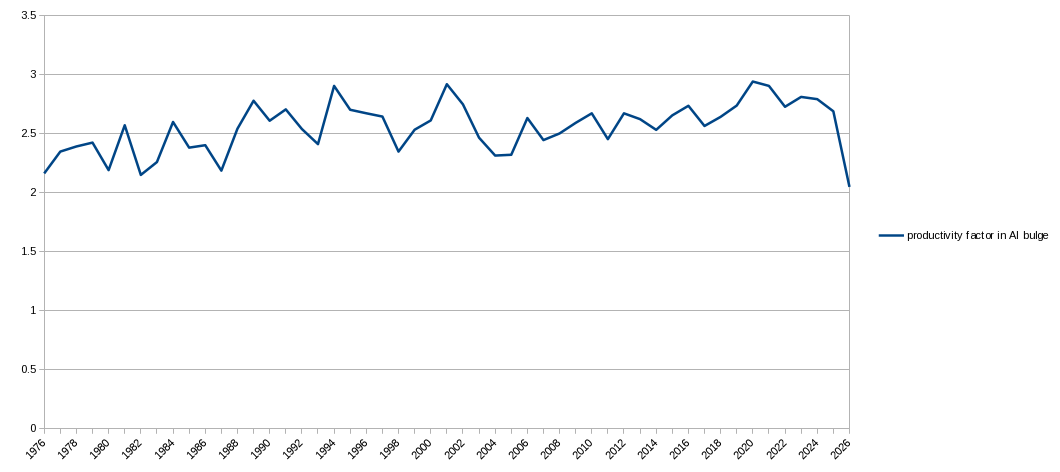}
    \caption{Increase of productivity in the AI bulge with respect to first publication year}
\end{figure}

Again, it is surprising that the picture appears to be quite uniform. Although the overall publication frequency tends to increase for younger generations in line with the general culture and environment, and hence one would expect that the ``enhanced productivity factor'' might decrease accordingly, it hovers mostly around 2.5 for all generations of mathematicians (naturally, except for the class of 2026).

\section{Conclusions}

Obviously, the advent of powerful LLM tools had a massive impact on mathematics in the course of 2026. Though the submissions to the arXiv reflect only a facet of the ongoing developments, they remain nonetheless an important open source of mathematical knowledge. From this corpus, it can be seen that the AI tools are widely employed by mathematicians of all generations, and generally lead to a significantly improved productivity. 

At the same time, the arXiv policies appear to be both sufficiently flexible for sharing a considerable amount of AI-supported results, and to serve, via its moderator community, as a first filter with respect to ``AI slop''. It establishes the responsibility of submitters and also enables reusing the new results for, e.g., (semi-)automated validation or further training of AI tools. 

It also reflects current challenges to the publication system. While the validation task benefits much from AI support, it makes a vast amount of results available which need to be digested and understood properly. Filtering and evaluating countless approaches may, however, become even more challenging when publications and solved problems become increasingly bad proxies for the created insight and knowledge. Currently, it seems like research mathematicians of all generations, who have developed skills in the traditional way, benefit much from employing tools which, in some sense, allow for an almost simultaneous indirect communication with all colleagues. Asking the right questions might have become more important than ever. But the threat of de-skilling is real, and it remains an urgent issue to develop reputation systems which reward the manifold aspects of mathematics understanding.

\printbibliography

\begin{info}
  For the biographies of Isabel Beckenbach and Olaf Teschke, see previous issues.
\end{info}

\printnotes
\end{document}